\documentclass[letterpaper,10pt]{article}
\usepackage{opticameet3} %% use version 3 for proper copyright statement
\usepackage{subfig}      %% Added for side-by-side figures

\newcommand\authormark[1]{\textsuperscript{#1}}

\usepackage{amsmath,amssymb}
\usepackage[colorlinks=true,bookmarks=false,citecolor=blue,urlcolor=blue]{hyperref} %pdflatex
\usepackage{graphicx}
\usepackage{cite}
\usepackage{epstopdf} % Required to include .eps files

\usepackage{mathtools,bm}

\DeclareMathOperator*{\minimize}{min.}
\newcommand{\m}[1]{\mathbf{#1}}
\newcommand{\myabs}[1]{\left\lvert#1\right\rvert}

\newcommand{\E}[1]{\mathbb{E} \left[{#1}\right]}

\renewcommand{\u}[1]{\underline{#1}}

\begin{document}

%-------------------------------------------------- Title -----------------------------------------------------%

\title{Probabilistic Constellation Shaping with Peak Power Constraint for Linear Precoding Systems}

%------------------------------------------------- Authors-----------------------------------------------------%

\author{Ramin~Babaee\authormark{1,*} and Martin Bouchard\authormark{1}}

\address{\authormark{1}School of EECS, U. of Ottawa, Ottawa, ON  K1N 6N5, Canada}
\email{\authormark{*}ramin.babaee@uottawa.ca} %% email address is required
\maketitle             % Create title and author

%-------------------------------------------------- Abstract ---------------------------------------------------------%
\begin{abstract}
We propose joint probabilistic shaping and precoding under a peak-power constraint. A convex optimization finds Markov probabilities to minimize average power while satisfying a peak limit, managing the average power/PAPR trade-off. Simulations show gain versus peak limit.
\end{abstract}

%-------------------------------------------------- Introduction Section -------------------------------------------------------%
\section{Introduction}
Probabilistic constellation shaping (PCS) aims to approach the Shannon limit~\cite{7307154}, while transmit-side precoding compensates for channel-induced inter-symbol interference (ISI). Prior work has explored optimizing the transition probabilities of Markov sources to maximize information rates over ISI channels~\cite{kavcic2001capacity}. Recently, we introduced a method to jointly optimize PCS and linear precoding by formulating a convex optimization problem to find the transition probabilities of a Markov source that minimizes the \textit{average} transmit power~\cite{babaee2025joint_precoding_adm}. However, minimizing only the average transmit power, as in~\cite{babaee2025joint_precoding_adm}, does not inherently control the \textit{peak} power. Linear precoding can generate high-energy symbol sequences when convolved with the shaped input, leading to a high peak-to-average power ratio (PAPR). This is a critical problem for peak-power constrained transmission systems. Transmitter shaping has been proposed specifically for PAPR reduction~\cite{levi2018papr_shaping} or related goals like receiver dynamic range control~\cite{levi2022tx_shaping_rx_dr}, often by avoiding problematic symbol sequences based on channel state.

A key challenge lies in controlling PAPR when combining PCS with linear precoding. While techniques like Tomlinson-Harashima Precoding (THP)~\cite{Tomlinson1971NewAE} bound amplitude, they integrate poorly with PCS. Prior shaping work has optimized Markov sources for maximum rate~\cite{kavcic2001capacity} or used state-dependent shaping to control PAPR~\cite{levi2018papr_shaping} or receiver dynamic range~\cite{levi2022tx_shaping_rx_dr}, but employed different optimization goals (e.g., maximum entropy) or implementation methods (e.g., puncturing, online precoding). Our work distinctly formulates a convex optimization problem to minimize average transmit power subject to simultaneous constraints on information rate and peak transmit power. This approach provides a direct framework for analyzing and managing the PAPR versus average power trade-off using stationary Markov probabilities, which can be implemented via \text{Markovian Arithmetic Distribution Matching (M-ADM)}~\cite{babaee2025joint_precoding_adm}. This paper extends our convex optimization framework~\cite{babaee2025joint_precoding_adm} to provide a method for deterministic PAPR control and analyzing the resulting trade-off between average power efficiency and peak power limits.

%-------------------------------------------------- Problem Formulation -------------------------------------------------------%
\section{PAPR-Constrained Joint Shaping and Precoding}
\label{sec:prob_precoding}
We aim to find the optimal probability mass function (PMF) $P(\m{A})$ for a sequence of $L$ consecutive symbols $\m{A} = [a_{m-L+1}, \dots, a_{m}]$, where $L$ is the length of the FIR precoding filter $\m{g}$. The symbols $a_m$ are drawn from an $M_B$-ASK constellation $\mathcal{C}$. The instantaneous power of a sequence $\m{A}$ after precoding is defined as $\mathcal{E}(\m{A}) = \myabs{\m{g}^\text{T} \m{A}}^2$.

Our goal is to minimize the average transmit power, denoted as $\sigma^2_T = \E{\mathcal{E}(\m{A})}$, subject to a minimum information rate $R$ (in bits/sym) and a hard constraint that the instantaneous power $\mathcal{E}(\m{A})$ never exceeds a limit $P_{\text{peak}}$. We model $P(\m{A})$ as a stationary Markov process of order $L-1$.

The new PAPR-constrained optimization problem is formulated as:
\begin{equation}
\label{eq_pcsh:form2}
\begin{aligned}
         & \minimize_{P} && \sum_{\m{A}} P(\m{A}) \cdot \mathcal{E}(\m{A}) \\ % Changed E to \mathcal{E}
         & \hspace{1ex} \text{s.t.} && \mathbb{H}(a_{m}|a_{m-1},\dots,a_{m-L+1}) \ge R,\\
         % --- NEW PAPR CONSTRAINT ---
         & && P(\m{A}) = 0, \quad \text{if } \mathcal{E}(\m{A}) > P_{\text{peak}} \\ % Changed E to \mathcal{E}
         % --- END NEW CONSTRAINT ---
         & && \sum_{a_{m-L+1}}P(a_{m-L+1},s_1\ldots, s_{L-1}) = \sum_{a_{m}}P(s_1,\ldots, s_{L-1}, a_{m}), \; \forall s_i \in \mathcal{C} \\
         & && \sum_{\m{A}} P(\m{A}) = 1, \quad P(\m{A}) \ge 0, \quad \forall \m{A}.\\
\end{aligned}
\end{equation}
The components of this optimization problem are defined as follows:

\textbf{Objective Function:} The objective $\sum_{\m{A}} P(\m{A}) \cdot \mathcal{E}(\m{A})$ represents the average transmit power ($\sigma_T^2$). It is the statistical expectation $\E{\mathcal{E}(\mathbf{A})}$ of the instantaneous power $\mathcal{E}(\m{A})$, taken over all possible $L$-symbol sequences $\m{A}$. Our goal is to find the probability distribution $P(\m{A})$ that minimizes this average power.

\textbf{Constraint 1: Rate Constraint:} The term $\mathbb{H}(a_{m}|a_{m-1},\dots,a_{m-L+1})$ is the conditional entropy of the Markov source. It measures the average uncertainty, or information, of the next symbol $a_m$, given knowledge of the $L-1$ previous symbols. This value represents the achievable information rate (in bits/symbol) of our shaped source. We constrain this rate to be at least our target rate $R$.

\textbf{Constraint 2: Peak Power Constraint:} This is the key addition to our framework. $P_{\text{peak}}$ is a pre-defined, deterministic peak power limit. The constraint $P(\m{A}) = 0, \text{if } \mathcal{E}(\m{A}) > P_{\text{peak}}$ is a hard constraint that enforces the optimizer to assign zero probability to any sequence $\m{A}$ that would produce an instantaneous output power $\mathcal{E}(\m{A})$ greater than this limit. This provides deterministic control over the maximum output power.

\textbf{Constraint 3: Stationarity Constraint:} This constraint ensures that the Markov process is stationary. It states that the probability of being in any given state of $L-1$ symbols (e.g., $s_1, \dots, s_{L-1}$) is constant over time. This is achieved by equating the total probability of all sequences ending in that state to the total probability of all sequences starting with that state.

\textbf{Constraints 4 \& 5: Probability Axioms:} These are fundamental axioms. $\sum P(\m{A}) = 1$ ensures the PMF is valid, and $P(\m{A}) \ge 0$ ensures all probabilities are non-negative.

This problem remains convex. The objective is linear in $P$, and all constraints, including the new peak power constraint (which is a set of linear equality constraints), define a convex feasible set~\cite{boyd2004convex}. The problem can thus be solved efficiently.

%-------------------------------------------------- NEW M-ADM SECTION -------------------------------------------------------%
\section{Markovian Distribution Matching}
\label{sec:madm}
To implement the optimal stationary distribution $P(\m{A})$ found in Section \ref{sec:prob_precoding}, a suitable distribution matching (DM) algorithm is required. Standard Arithmetic Distribution Matching (ADM) algorithms typically assume an IID target distribution~\cite{7322261}. We utilize the Markovian ADM (M-ADM) proposed in~\cite{babaee2025joint_precoding_adm}, which is specifically designed for target distributions with transition probabilities.

M-ADM is the dual of arithmetic coding. It maps a sequence of uniformly distributed input bits $\bm{s}$ to a sequence of output symbols $\bm{c}$ that adheres to the desired conditional distribution $p_\text{code}(c_i|c_{i-1}, \dots, c_{i-L+1})$, derived from $P(\m{A})$. This mapping is achieved by recursively refining two intervals. A 'source interval' $[0, 1)$ is refined based on the uniform probability of the input bits. Concurrently, a 'code interval' $[0, 1)$ is refined based on the target conditional probabilities. When the source interval is contained within a code sub-interval, the corresponding symbol is output. The key difference from standard ADM is that the code interval refinement at each step depends on the state of the $L-1$ previously generated symbols, thus enforcing the Markovian dependency found by the optimizer.

As noted in~\cite{babaee2025joint_precoding_adm}, M-ADM is a fixed-to-variable length algorithm. Consequently, buffering is required in a practical implementation to manage rate variations and interface with a fixed-rate FEC.

%-------------------------------------------------- Simulation Results -------------------------------------------------------%
\section{Simulation Results}
\label{sec:simulaion_results}
We analyze the performance of our general PAPR-constrained precoding framework for the practical $L=2$ case. We model a first-order IIR channel $H(z) = 1/(1+cz^{-1})$, where the 2-tap precoder is $G(z) = 1+cz^{-1}$. The baseline for signal power is the standard THP with an unshaped constellation (e.g., 4-ASK for $R=2$). The shaping gain (y-axis) is the reduction in $\sigma^2_T$ relative to this baseline. The peak amplitude limit (x-axis) is the constraint $A_{\text{peak}} = \sqrt{P_{\text{peak}}}$, plotted in dB.

\begin{figure}[h!]
\centering
\subfloat[Transmit signal power gain vs. peak limit for different information rates ($R=1, 2, 3$ bits/sym). Channel is fixed with $c=0.5$. \label{fig:rate_sweep}]
{\includegraphics[width=0.48\columnwidth]{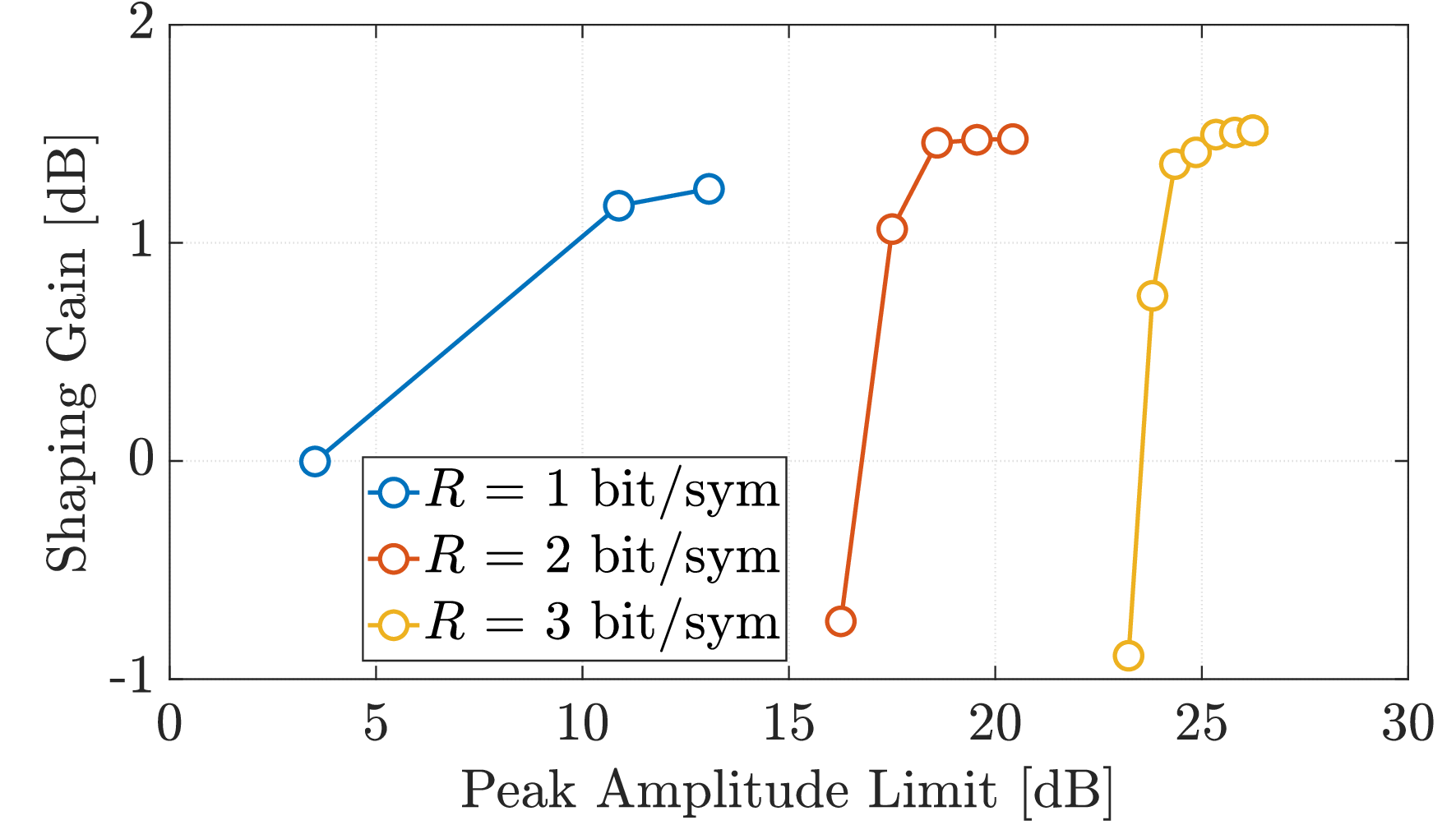}}
\hfill
\subfloat[Transmit signal power gain vs. peak limit for different channel taps ($c=0.00$ to $0.75$). Rate is fixed at $R=2$ bits/sym ($L=2$). \label{fig:chan_sweep}]
{\includegraphics[width=0.48\columnwidth]{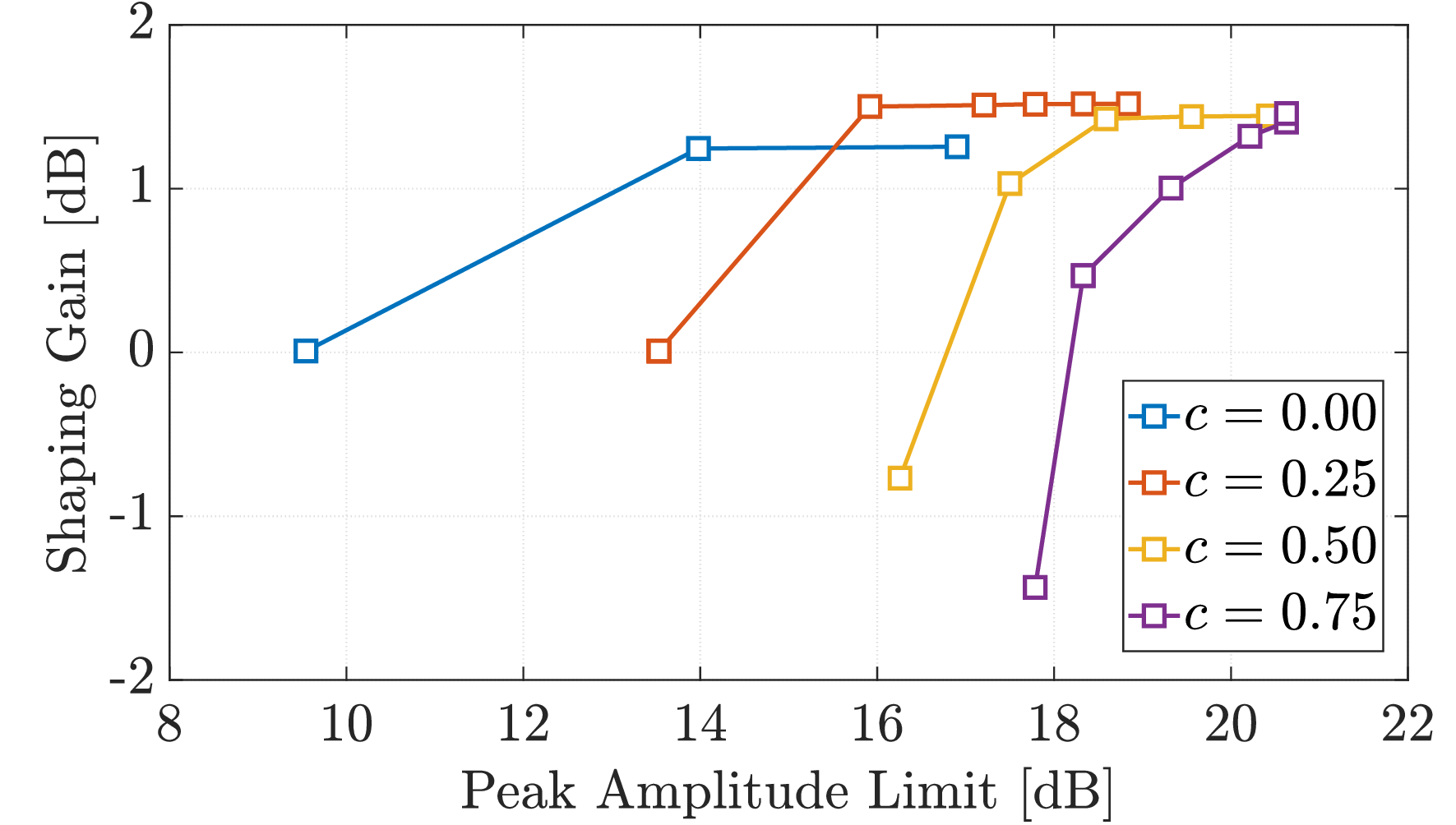}}
\caption{Average power gain trade-offs for PAPR-constrained probabilistic precoding where $G(z)=1+cz^{-1}$.}
\label{fig:tradeoffs}
\end{figure}

Fig. \ref{fig:tradeoffs} shows the two fundamental trade-off curves obtained from solving the optimization problem in (\ref{eq_pcsh:form2}) over a sweep of $P_{\text{peak}}$ values. Fig. \ref{fig:tradeoffs}(a) plots the gain vs. peak limit for a fixed channel tap of $c=0.5$. We show curves for $R=1$ (4-ASK shaped vs 2-ASK baseline), $R=2$ (8-ASK shaped vs 4-ASK baseline), and $R=3$ (16-ASK shaped vs 8-ASK baseline). As the peak limit is tightened (moved left), the optimizer is forced to discard high-energy sequences, causing the average power gain to drop. This confirms that higher-rate systems are more sensitive to peak-power constraints.

Fig. \ref{fig:tradeoffs}(b) shows the impact of channel severity for a fixed rate of $R=2$. The channel tap $c$ is swept from 0.00 to 0.75. This illustrates how the PAPR constraint interacts with the channel's ISI. More severe channels (larger $c$) yield different high-energy precoder-output sequences, leading to different trade-off curves. In all cases, a clear "knee" is visible, demonstrating the point at which the peak-power constraint becomes the dominant limiting factor.

The results clearly illustrate the cost of PAPR control. When the peak amplitude limit is loose (right side of the plots), the constraint is inactive, and the proposed method achieves the full shaping gain, approaching 1.5 dB for $R=2, 3$ as expected~\cite{babaee2025joint_precoding_adm}. As the peak limit is tightened, the shaping gain progressively decreases because the optimizer must exclude power-efficient high-peak sequences. For very strict peak limits (left side of the plots), the shaping gain becomes negative. This indicates that the average power required to meet both the rate and peak constraints exceeds that of the baseline unshaped THP, making standard THP more efficient under such stringent PAPR conditions.

It is worth noting that standard THP, used here as the baseline, possesses an inherent amplitude-bounding property. For an $M$-PAM constellation $\mathcal{C} = \{-(M-1), \dots, M-1\}$, the THP output is confined to $[-M, M]$~\cite{Tomlinson1971NewAE, 1091221}. Our linear precoding approach lacks this intrinsic bound, necessitating the explicit peak power constraint $P_{\text{peak}}$ for PAPR management.

%

%-------------------------------------------------- Conclusion -------------------------------------------------------%
\section{Conclusion}
\label{sec:conclusion}
We have proposed a convex optimization framework for joint probabilistic precoding and deterministic PAPR control. By introducing a hard peak-power constraint into the optimization problem, we can directly manage the trade-off between average power efficiency and peak-power limits. Simulation results quantify this trade-off, showing the average power penalty required to maintain a target rate under a given peak-power constraint. This method provides a practical path toward designing power-efficient, PAPR-aware precoding systems. Alternatively, the problem could be formulated to allow exceeding the peak power limit with a target probability. In this work, the effect of pulse shaping was neglected; a more comprehensive analysis should include its impact.
%-------------------------------------------------- Bibliography Section -------------------------------------------------------%

%%%%%%%%%%%%%%%%%%%%%%%%%%%%%%%%%%%%%%%%%%%%%
%---------------------------------------------- End of Document -----------------------------------------------%
\end{document}